\documentclass[pdflatex,iicol,sn-basic,Numbered]{sn-jnl}
\usepackage{graphicx}
\usepackage{amsmath,amssymb}
\usepackage{booktabs}
\usepackage{makecell}
\usepackage{array}
\usepackage{xcolor}
\graphicspath{{./}}

\newcommand{\papertitle}{Social-media coordination signals and later retractions: a pre-specified test on the open citation graph}
\newcommand{\papershorttitle}{Coordination signals and later retractions}
\newcommand{\paperkeywords}{Coordinated behaviour, Citation networks, Research integrity, Retraction, Screening, OpenCitations}
\makeatletter
\renewenvironment{table*}[1][t]{\@dblfloat{table}[#1]\begin{center}\begin{threeparttable}\tablebodyfont
\renewcommand\footnotetext[2][]{{\removelastskip\vskip3pt\let\tablebodyfont\tablefootnotefont
\hskip0pt\if!##1!\else{\smash{$^{##1}$}}\fi##2\par}}}{\end{threeparttable}\end{center}\end@dblfloat}
\makeatother
\usepackage{tcolorbox}
\tcbuselibrary{breakable}
\newcounter{esmbox}
\renewcommand{\theesmbox}{S\arabic{esmbox}}

\hypersetup{pdftitle={\papertitle}, pdfauthor={Hossein Mohasel Arjomandi}, pdfkeywords={\paperkeywords}}

\begin{document}

\title[\papershorttitle]{\papertitle}

\author*[1]{\fnm{Hossein} \sur{Mohasel Arjomandi}}\email{hosseinm@microsoft.com}
\equalcont{ORCID 0000-0002-2529-3933. The views expressed in this article are the author's own and do not necessarily
reflect those of Microsoft.}
\affil*[1]{\orgname{Microsoft}, \orgaddress{\street{One Microsoft Way}, \city{Redmond}, \postcode{98052-7329},
\state{WA}, \country{USA}}}

\abstract{%
This study tests whether signals that expose coordinated social-media accounts (shared rare links, copied content,
synchronized bursts), translated to the citation graph, mark later-retracted papers. Six coordination traces were
computed for 10,510,443 biomedical papers (2015 to 2023) on the January 2024 open citation graph and linked to
retractions from February 2024 to October 2026. The design, pre-specified in a private repository and frozen by hash,
had its inference validated on simulated data before linkage. The primary signal flagged papers sharing at least three
rarely cited references, and no recorded ORCID author, with another paper. Of 28,800 flagged papers, 15 were later
retracted (5.21 per 10,000, against 4.30 for other papers), in 9 journals, fewer than the 10 required, so the
association within journal, year and reference-list length was not estimable. A broader pre-specified version,
counting references cited up to 10 times as rare, was estimable, with 146 retractions among 261,728 flagged papers and
an odds ratio of 1.17 (95\% interval 0.80 to 1.69, descriptive). Adding the coordination signals to an established
signal, citing already retracted papers, gave no detectable precision gain among the top 10,000 papers (difference
\textminus{}0.0011, 95\% interval \textminus{}0.0027 to 0.0005). Lockstep groups held 17 retractions among 2,495
papers (68.14 against 4.54 per 10,000), but in only 4 journals. A post hoc check found benign reasons for 148 of 150
random flagged pairs. The study did not establish an association with recorded later retraction. The broader signal's
interval lay below 2, but a modest association cannot be excluded.}


\maketitle

\section{Introduction}\label{sec:intro}

Social-media research has built a toolkit for finding accounts that act together more often than chance allows. Such
accounts share the same links within a short interval \citep{giglietto2020village}, post copies of the same content
\citep{keller2020astroturfing,schoch2022coordination}, and act on the same objects in lockstep
\citep{beutel2013copycatch} or in loosely synchronized bursts \citep{cao2014synchrotrap}. A general pipeline links
accounts through the traces they share, down-weights popular objects and keeps the strongest links
\citep{pacheco2021coordinated}. Traces of this kind separated the accounts of documented astroturfing campaigns from
ordinary users \citep{keller2020astroturfing,schoch2022coordination}.

Science has coordinated actors too. Paper mills and authorship-for-sale services produce manuscripts and sell places
on their bylines \citep{porter2024fabricated}. Articles linked by duplicated images form groups that are highly
concentrated in publication year and publisher, which suggests batch production \citep{richardson2025entities}.
Paper-mill papers retracted in 2022 often referenced or were cited by other paper-mill retractions
\citep{candal2024references}, and citations can be bought outright \citep{ibrahim2025mills}. If such actors leave
traces like those of coordinated accounts, the open citation graph should show them.

Two recent studies came close to this idea. \citet{scancar2026pnas} flagged papers in 20 high-impact cancer journals
with a text classifier trained on retracted paper-mill papers. Citations to flagged papers came more often from other
flagged papers, and the authors suggested that reference lists may offer an additional first-line screening tool.
\citet{erdogan2026farming} found groups of papers with identical reference lists around suspected citation-boosting
accounts on ResearchGate and read them as coordinated boosting. Both studies are cross-sectional. They start from
flagged papers or accounts, and neither tests a citation signal against an outcome observed after the signal was
measured.

Such a test matters because papers cite the same works for many ordinary reasons. Reviews and guidelines cite the same
literature, teams cite their own earlier papers, special issues gather papers on one topic, and authors copy references
from other reference lists \citep{simkin2003read}. On social media too, not all duplicate content is coordination
\citep{shafin2026duplicates}, and the density of a group alone says little about how well coordination can be detected
\citep{iannucci2026detectability}. For research integrity, a citation signal is useful only if it marks papers whose
problems are confirmed later, and only if it adds to the signals already in use.

This study runs that test. I translated six social-media coordination traces to the citation graph and computed them
for 10,510,443 biomedical papers on the open citation graph of January 2024. The traces were frozen, then linked to
retractions issued from February 2024 to October 2026, and compared within journal, publication year and reference-list
length. The design, the traces, the primary test and its decision rule were fixed in a specification frozen by hash
before any trace was linked to a retraction. The inference procedure was then checked on simulated null data. It
failed twice, and two amendments followed, still before the link. Retraction is an imperfect outcome. Many problematic
papers are never retracted, and a retraction does not prove misconduct. Retractions are, however, the largest public
record of problems confirmed by journals, and those used here were all issued after the graph was fixed.

The study makes four contributions.
\begin{itemize}
\item It provides a pre-specified, time-split test of coordination signals from social-media research against later
retractions, using only open data.
\item It reports what a careful design could and could not establish. The study did not establish an association with
recorded later retraction, because the primary association could not be estimated at this outcome rarity. A broader
pre-specified version of the primary signal could be estimated, and its odds ratio was close to 1. The specified
screening comparisons found no detectable gain at 10,000 papers from adding the coordination signals to an established
signal, citing papers that were already retracted \citep{arjomandi2026prospective}.
\item It documents inference under crossed dependence by journal, coordination group and retraction episode, including
a blind validation that failed twice before the final procedure passed.
\item It describes coordinated citing patterns at the level of groups and journals, including their synchrony, their
spread across journals, the journals that receive their citations, and one trace, lockstep groups, whose later retractions are
concentrated in a few journals. A post hoc hand-check of random flagged pairs shows the benign reasons behind most of
them.
\end{itemize}
The study belongs to an open-data series on manipulation signals at the level of journals
\citep{arjomandi2026stacking}, papers \citep{arjomandi2026prospective} and authors (an unpublished study by the author,
Sect.~\ref{sec:design}). It
asks whether detection methods from another field add to them.
\section{Related work}\label{sec:related}

\subsection{Coordination detection on social media}\label{sec:rel-social}
\citet{giglietto2020village} described coordinated link sharing as networks of Facebook pages, groups and profiles that
shared the same news articles within a very short period. \citet{keller2020astroturfing} studied the accounts of an
astroturfing campaign identified in court proceedings and found that traces of coordination separated them from regular
users better than the features of single accounts. \citet{schoch2022coordination} found co-tweeting and co-retweeting
among the accounts of every campaign in Twitter's archive of astroturfing, and little of it among comparison users.
\citet{pacheco2021coordinated} gave a general pipeline. Behavioural traces define a bipartite network of accounts and
features, weights can down-weight popular features, the network is projected onto the accounts, and the strongest edges
are kept and clustered. Other work estimates a degree of coordination rather than a binary label
\citep{nizzoli2021uk}, and a recent survey reviews the definitions and methods \citep{mannocci2024survey}.

Graph fraud detection supplied several of the traces. CopyCatch finds groups that act on the same objects within the
same time windows, which it calls lockstep behaviour \citep{beutel2013copycatch}. SynchroTrap clusters accounts that
act similarly at around the same time for a sustained period \citep{cao2014synchrotrap}. CatchSync scores behaviour
that is both synchronized and rare \citep{jiang2014catchsync}, and FRAUDAR is built to resist camouflage, in which
fraudulent accounts add honest targets to look normal \citep{hooi2016fraudar}. Coordination across platforms is a
newer target \citep{cinus2024crossplatform}.

Recent work has turned to what such detectors can and cannot show. Null models conditioned on activity and popularity
test pairs of accounts against chance \citep{silva2026null}. On 26 labelled datasets, the choice of null model changed
the results, and density alone was uninformative of detection performance \citep{iannucci2026detectability}. Generic
duplicates create noisy coordination links \citep{shafin2026duplicates}, and general coordination detectors can
reinforce power imbalances \citep{magelinski2022sync}. In this literature the positives are campaigns documented by
courts or platforms, and each campaign contributes many accounts that acted together
\citep{keller2020astroturfing,schoch2022coordination}.

\subsection{Coordination and manipulation in science}\label{sec:rel-science}
Integrity research has found coordinated production behind problematic papers. Image duplications link PubPeer-flagged
articles into groups concentrated in year and publisher, and only 34.1\% of these articles had been retracted
\citep{richardson2025entities}. Co-authorship networks carry fingerprints of authorship for sale
\citep{porter2024fabricated}. Paper-mill retractions reference and cite each other \citep{candal2024references}, and
papers flagged by a text classifier in cancer journals cite each other more often than other papers do
\citep{scancar2026pnas}. That classifier was trained on retracted paper-mill papers \citep{scancar2026bmj}, and a
reproduction found that domain words and a Chinese-English writing style shift its predictions
\citep{shao2026bias}. Copy-paste also appears inside peer review, where fake referee accounts reuse comments
\citep{day2022peerreview}. The editorial process can also shape reference lists. In coercive citation, editors pressure authors
to cite their journals \citep{wilhite2012coercive}. \citet{baas2019rogue} used the citation records of 69,000 reviewers
of Elsevier journals to estimate how often reviewers add citations to their own work during review. They analysed the
54,821 reviewers cited at least once by a paper they reviewed and estimated that 433 of them (0.79\%) were highly
suspicious. References registered in Crossref metadata but absent from the article distort citation
counts \citep{besancon2024sneaked}.

Citation patterns have been used for integrity screening before. Two papers that cite the same work are
bibliographically coupled \citep{kessler1963coupling}, one of the oldest relations in bibliometrics. The placement and
order of citations reveal disguised plagiarism \citep{gipp2014cbpd}, and a heterogeneous graph of citation relations
helps classify paper-mill papers \citep{zhang2025papermill}. Red flags for paper mills also arise at the level of special issues and their editors
\citep{bishop2023hindawi}. At the journal level, the CIDRE algorithm finds groups of journals that exchange citations
anomalously \citep{kojaku2021cidre}, and an audit on open data compared it with Clarivate's journal suppressions
\citep{arjomandi2026stacking}. \citet{erdogan2026farming} described a reference-list signal of coordinated boosting, groups
of papers with identical reference lists, around five suspected accounts on ResearchGate. In a graph
screening of OpenAlex, a naive case-control comparison produced spurious detectors through a prominence confound
\citep{samarek2026graph}, a warning for any comparison of flagged and unflagged units.

\subsection{Tests against later retractions}\label{sec:rel-tests}
Few signals have been tested against retractions that happened after the signal was measured. In an earlier temporal validation on the same graph, citing an
already retracted paper predicted later retraction within journal and year, but screened poorly
\citep{arjomandi2026prospective}. Reference-list features fixed at publication raised the out-of-time area under the
curve from 0.49 to 0.66 in a sample of 219 retracted and 184 control papers \citep{zhang2026bornflawed}. A deployed
screening tool reported signals in nearly all of one publisher's recent retractions, but those retractions happened
before the version that was tested had been built \citep{day2024papermillalarm}. A study of the citation impact and
lifespan of more than 50,000 retracted papers also found that retractions cluster within citation networks, and that
papers citing retracted work were more often retracted themselves \citep{lou2026beyond}. A detector that combines text,
images and references to known paper-mill articles has been proposed \citep{mukherjee2026fused}.

\subsection{Gap}\label{sec:rel-gap}
Social-media research has a mature toolkit for coordination, and integrity research has shown that problematic papers
can be produced in batches and cite each other. These findings are cross-sectional or retrospective. I found no study
that translates the coordination toolkit to the citation graph and tests a paper-level coordination signal against
retractions issued after the signal was measured. The relations themselves are not new, since most of the traces
below are bibliographic coupling under restrictions of rarity and time. What is new is their translation from the
coordination toolkit, the exclusion of benign links, and the test against retractions issued after the graph was fixed.
The present study does this on open data, against the signals of that earlier validation.
\section{Data and methods}\label{sec:methods}

In brief, the study has four steps. First, six coordination traces were computed for the biomedical papers of 2015 to
2023 on the citation graph of January 2024, without any information on retractions, and the table of traces was
frozen. Second, a written specification fixed the populations, the primary test, its decision rule and the reporting
rules, and the inference procedure was checked on simulated data. Third, the frozen traces were linked to retractions
issued from February 2024 to October 2026, and papers with a trace were compared with other papers of the same journal,
publication year and reference-list length. Fourth, the traces were compared as screening tools with an established
signal, citing papers that were already retracted. Analyses added after the evaluation are labelled post hoc
(Sect.~\ref{sec:posthoc}).

\subsection{Design and pre-specification}\label{sec:design}
The study is a temporal validation with frozen scores, the design of an earlier study of links to retracted papers
\citep{arjomandi2026prospective}. Every
trace was computed from the citation graph as it stood at $T_0$~=~31 January 2024 and written to a table whose SHA-256
hash was recorded. Only then were the traces joined with retractions whose first notice fell after $T_0$ and on or
before $F^*$~=~30 October 2026, the date of the frozen Retraction Watch copy. All of these retractions had happened
before the study was designed, so this is a historical cohort with a time split, not a prospective study, and the
protection against fitting the analysis to the outcome is the frozen design.

The study follows a pre-specified design in a private repository, frozen by hash. It fixed every element reported
here, from the populations to the reporting rules. Version 1 was frozen on 30 November 2026 with a SHA-256 hash
beginning 03daad86adc100cc. The two amendments of Sect.~\ref{sec:validation} changed it to hashes beginning
cfd5f0776c6d6e08 and ff41471a4d5ae17c. Every later run, including the evaluation run of 1 December 2026, recorded the
hash in force and refused to run on any other. The specification was not registered with a third party, so the order
of the steps rests on the recorded hashes and run records, which are released with the code
\citep{arjomandi2026coordarchive}.

The specification was written after the literature review, a label-free sizing with synthetic power and label-free
dependence diagnostics. The draft went through five rounds of review, and each amendment through one, all by an AI
reviewer, a separate agent of the coding assistant of Sect.~\ref{sec:ai}. No independent person reviewed the
specification or its amendments. The author also knew the earlier study and three unpublished studies by the author on
the same graph and the same Retraction Watch copy. These examine author-level citation-ring signals, the disruption
index of retracted papers and misconduct retractions among coauthors. The results of the earlier study, the
citation-ring study and the disruption study were known when the specification was written, so the outcome labels are
not new to the author. This study is out of sample with
respect to the January 2024 graph, not with respect to the labels. No trace of this study was joined to a retraction
label from after $T_0$ before the evaluation run.

Part of the metadata is retrospective. OpenCitations Meta version 7 dates from February 2024, and biomedical membership
and publication types come from the PubMed 2026 baseline. Both are later than $T_0$, so a screen run on 31 January 2024
could not have used these filters. The sensitivity analysis with $T_0'$~=~30 September 2023 moves only the outcome
cut-off on the same graph.

\subsection{Data}\label{sec:data}
The citation graph is the January 2024 OpenCitations release \citep{peroni2020opencitations} as parsed by
\citet{arjomandi2024dataset}, in the tables of an earlier audit of citation stacking \citep{arjomandi2026stacking}. It
is effectively complete up to about September 2023 \citep{arjomandi2026prospective}. Publication dates, DOIs, titles,
issues, record types and the ORCID iDs of authors come from OpenCitations Meta \citep{massari2024meta,ocmeta2024dump}. A
publication is biomedical by the rule of the earlier study \citep{arjomandi2026prospective}, which uses the PubMed
identifiers in Meta and the DOIs of the PubMed 2026 baseline. Its publication types flag reviews, guidelines and errata.

Retractions come from the Retraction Watch database distributed by Crossref \citep{rittman2025rw}, frozen at the
repository commit of 30 October 2026. They were linked to graph nodes by DOI and PubMed identifier as in the earlier
study \citep{arjomandi2026prospective,arjomandi2026retracteddata}. Only records whose nature is Retraction count. The
comparison signals come from the frozen score table of that study. S1 is the number of a paper's references to papers
retracted by $T_0$, S2 is their share of its references, and B is its journal's retraction rate at $T_0$, shrunk
towards the overall rate. Journal suppressions are the public Clarivate lists as compiled for the audit
\citep{arjomandi2026stacking}, and journal names come from the ISSN Portal \citep{issn2026portal}.

\subsection{Populations and outcome}\label{sec:populations}
The scoring set Q holds the biomedical graph nodes with a publication year from 2015 to 2023, a journal and at least one
reference (10,510,443 papers). All traces, duplicate works, coordination groups and strata were built on Q without
retraction information of any kind. A paper is in R0 if its first Retraction Watch notice is dated at or before $T_0$. The evaluation population is Q without R0, without papers that PubMed types as review,
guideline or erratum, and restricted to papers whose Meta type is journal article (Online Resource 1,
Fig.~S1). A positive is a paper of the evaluation population whose first notice falls after $T_0$ and on or
before $F^*$, and that was not reinstated by $F^*$. Papers without a publication month enter only the analyses whose
trace needs no month.

Four overlapping outcome classes come from Retraction Watch reason strings, as in the citation-ring study. The paper-mill class has the reason Paper Mill. The referencing or peer-review class has any of
Concerns/Issues about Referencing/Attributions, Compromised Peer Review, Concerns/Issues about Peer Review and Rogue
Editor. The other-misconduct class has any reason from a fixed misconduct list other than these four. The
honest-error-only class has an error reason and none of the other three classes, and it serves as a negative-control
outcome \citep{lipsitch2010negative}. Here paper mill is only the name of a reason class of retracted papers.

\subsection{Coordination traces}\label{sec:traces}
\begin{figure*}[tp]
\centering
\includegraphics[width=\textwidth]{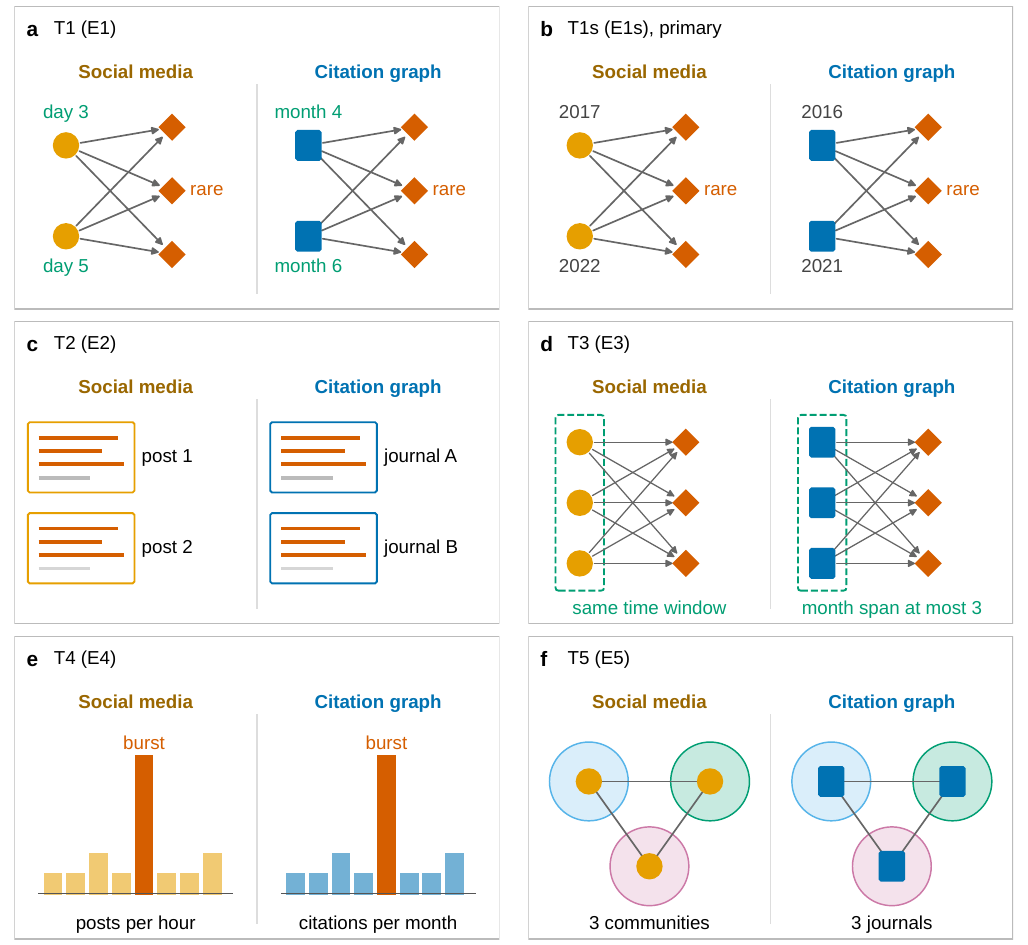}
\caption{The six coordination traces as translations of social-media coordination signatures (schematic, with the
thresholds of the specification). In each panel the social-media signature is on the left and its citation-graph analogue on
the right. Circles are accounts, squares are papers and diamonds are shared rare items. (a) T1. Accounts share the same
rare links in a short window, and papers cite at least 3 of the same rare targets (in-degree at most 5), with
publication months at most 3 apart. (b) T1s, the primary trace, is T1 without the month condition. (c) T2. Posts are
near-identical copies, and reference lists in different journals, with at least 10 references each, have a Jaccard
similarity of at least 0.7. (d) T3. Groups act together on the same items, and triples of papers cite the same at least
3 targets (in-degree at most 10) within a month span of at most 3. (e) T4. Posts on one item burst in one window, and at
least 5 citations to one target in one month come from at least 5 journals and hold at least half of its dated
citations. (f) T5. A coordinated network spans communities, and a paper's T1 partner component spans at least 3
journals. Duplicate records of the same work and pairs of papers with a shared recorded ORCID author never count as
partners}
\label{fig:traces}
\end{figure*}

Table~\ref{tab:traces} and Fig.~\ref{fig:traces} show the six traces and their social-media analogues. A rare target is a graph node with an all-time in-degree of at most 5. Months come from Meta
publication dates, a proxy for when a paper's references were chosen. Duplicate records, linked
by DOI key or normalised title key, form works, which count once as partners and never partner their own members.
Pairs with a title similarity of at least 0.9 are never partners but are not merged into works, which keeps the largest
work at 8 papers (Online Resource 1, Sect.~S2). Two papers form a same-team pair if they share at least one recorded
ORCID author, and same-team pairs are never partners. A partner is thus a paper with no shared recorded ORCID author,
which may still come from the same team. An eligible paper is a paper of Q that is not a review, guideline or
erratum. Papers of R0 remain eligible partners.

T1 and T1s are bibliographic coupling \citep{kessler1963coupling} restricted to rare references. T1 counts the distinct eligible partner works that
share at least 3 rare targets with a paper and were published at most 3 months before or after it. T1s is T1 without
the month condition. T2 counts, for a paper with at least 10
references, the partner works in another journal, also with at least 10 references, whose reference lists have a Jaccard
similarity of at least 0.7. Candidate pairs come from MinHash \citep{broder1997resemblance} locality-sensitive hashing
(120 hashes in 40 bands of 3 rows), and every candidate is verified exactly. T3 is membership of a lockstep group,
a connected component of triples of eligible papers that all cite the same at least 3 targets of in-degree at most 10,
within a span of at most 3 months, with no duplicate or same-team pair among them. T4 marks a paper published in the
month of a burst cell whose target it cites. A burst cell is a target and a month with at least 5 citations from
eligible papers of that month, one per work, from at least 5 journals, where that month holds at least half of the
target's month-dated citations from eligible papers. T5 marks a paper whose component in the graph of T1 partners spans
at least 3 journals.

The traces use fixed thresholds, not significance against a null model as in recent coordination detectors
\citep{silva2026null,iannucci2026detectability}. A degree- and time-preserving null of the bipartite graph of citing
papers and cited targets was planned at the literature stage but not carried into the specification. The
specification set the thresholds from label-free sizes and narrowed the claims, so that a trace describes a citing
pattern and calls no pair anomalous. At an in-degree of at most 5 and at least 3 shared targets, the graph of pairs stayed
fragmented. At an in-degree of 20 it percolated, and one shared rare target was too common to inform (44.1\% of the
papers had such a partner). Unlike a null model, the thresholds do not condition on a paper's number of references or
date, which the strata of the association analyses do instead. A null model would change which pairs are flagged, not
the logic of the test.

Each trace defines a binary exposure. E1 is T1 at least 1, E1s is T1s at least 1, E2 is T2 at least 1, and E3, E4 and
E5 are the memberships above. E\_any is E1s or E2 or E3 or E4. The composite CS, used only for screening, is the sum
E1s + E2 + E3 + E4 (0 to 4).

\begin{table*}[tp]
\caption{The coordination traces, their social-media analogues and their sizes on the frozen January 2024 graph.
Exposed papers are counted among the 9,185,327 eligible papers of the scoring set Q, before the retraction labels were
joined}\label{tab:traces}
\footnotesize
\begin{tabular*}{\textwidth}{@{\extracolsep\fill}p{2.1cm}p{3.4cm}p{6.0cm}rr@{}}
\toprule
Trace & Social-media analogue & Citation-graph definition & Units & Exposed\\
\midrule
T1 (E1) & Coordinated link sharing \citep{giglietto2020village,pacheco2021coordinated} & Partner shares at least 3 rare
targets (in-degree at most 5), with publication months at most 3 apart & 4,246 pairs & 8,034\\
T1s (E1s),\newline primary & Shared rare items at any time \citep{pacheco2021coordinated} & As T1, without the month condition &
16,247 pairs & 29,020\\
T2 (E2) & Copy-paste content \citep{keller2020astroturfing,schoch2022coordination} & Reference lists with Jaccard
similarity at least 0.7, in another journal, at least 10 references each & 4,099 pairs & 6,244\\
T3 (E3) & Lockstep behaviour \citep{beutel2013copycatch} & Triples citing the same at least 3 targets (in-degree at most
10) within at most 3 months & 751 groups & 2,525\\
T4 (E4) & Synchronized bursts \citep{cao2014synchrotrap} & At least 5 citations to one target in one month from at least
5 journals, holding at least half of its dated citations & 338 cells & 1,777\\
T5 (E5) & Coordination across communities \citep{cinus2024crossplatform} & The paper's T1 partner component spans at least
3 journals & & 305\\
E\_any & & E1s or E2 or E3 or E4 & & 38,425\\
\botrule
\end{tabular*}
\footnotetext{Duplicate records of the same work, title-similar pairs and same-team pairs (a shared ORCID author) never
count as partners. Units are the pairs, groups or cells that define each trace in the frozen scoring run}
\end{table*}

\subsection{Primary exposure and decision rule}\label{sec:primary}
The primary exposure was chosen before the freeze from a label-free sizing, by a rule written before the sizing. The
rule took E1 if its simulated power at an odds ratio (OR) of 2 was at least 0.8, otherwise E1s if it reached 0.8, and
otherwise E\_any. The sizing used 500 synthetic simulations per OR at the base rate of the earlier study, with a
journal random effect. At an OR of 2, E1 reached 41.8\% power, E1s 81.6\% and E\_any 89.8\%, so E1s is the
primary exposure. These are powers of the plain estimator. The complete procedure, with the count gates of
Sect.~\ref{sec:estimation} and the widened interval of Sect.~\ref{sec:dependence}, had 57.0\% power at an OR of 2
(Sect.~\ref{sec:res-validation}), so the choice rested on a power that the final procedure did not reach.

The count gates of Sect.~\ref{sec:estimation} were the main risk, and it was visible before the join. With the 29,020
eligible papers that the frozen table marked with E1s (Table~\ref{tab:traces}) and the earlier study's base rate of 4.12
per 10,000, about 12 exposed positives were expected with no association and about 24 at an OR of 2. The gates need at
least 10 in 10 distinct journals, groups and episodes. In the blind validation without association, 500 of 874
datasets of scenario (b) without batches gave a decision-eligible interval. At this outcome rarity, the gates could fail
whatever the trace measured. A1 was kept as the primary analysis, as specified. The counts after the join, 28,800
exposed papers and a base rate of 4.30 per 10,000, give about 12 and 25, close to these expectations.

The decision rule of the primary analysis (A1) was fixed in advance. A1 shows an ``association within journal, year and
reference length'' if its interval, widened by its validated factor, lies above 1. It shows ``no detectable
association'' if the ratio is estimable, the analysis is not dependence-limited and the interval includes 1. Otherwise
it is ``not estimable'' or ``dependence-limited''. If the power of the complete procedure at an OR of 2, in validation
scenario (b) at the batch level selected after the join, is below 0.8, ``no detectable association'' is written as
``inconclusive''.

\subsection{Estimation within strata}\label{sec:estimation}
Strata are journal $\times$ publication year $\times$ reference-count decile, with deciles computed once over the
eligible papers of Q without labels. The estimator is the
Mantel-Haenszel OR \citep{mantel1959}. Strata without both exposed and unexposed papers or
without any positive do not contribute. The Robins-Breslow-Greenland interval
\citep{robins1986estimator} is reported as well. A ratio is reported only if the Mantel-Haenszel numerator and
denominator are positive and finite, there are at least 10 exposed positives, and these positives fall in at least 10
distinct clusters of each of the three factors J, G and R defined below. Otherwise the analysis is not estimable and is
reported with counts and rates only, never with a ratio.

\subsection{Dependence and intervals}\label{sec:dependence}
Papers that share a journal, a coordination group or a retraction episode are not independent. Merging journals linked by
trace units percolated in label-free diagnostics, with 89.63\% of the A1 population in one component, and no Leiden
partition \citep{traag2019leiden} repaired for conductance \citep{leung2023network} was admissible (Online Resource 1,
Sect.~S2). The dependence is crossed instead. Every paper has one value of each of three factors. J is its
journal. G is its coordination group, the connected component of its links under the units of the trace analysed
together with its work, built on Q without labels (a singleton if it has none). R is its retraction episode, built after the join for the variance only, which links
positives by a shared notice key, by a shared ORCID author with notices at most 365 days apart, or by the same publisher
and notice date. Papers that are not positives are singletons in R.

For an estimate $\hat\theta$ (log scale for ratios), $V_X$ is its variance over 1,000 replicates of a one-way cluster
bootstrap on clusters $X$, with one Poisson(1) weight per cluster. With $X$ in J, G, R and their intersections JG, JR,
GR and JGR,
\begin{equation}
V = V_J + V_G + V_R - V_{JG} - V_{JR} - V_{GR} + V_{JGR},
\end{equation}
the three-way cluster-robust form of \citet{cameron2011multiway}. If $V$ is below the largest one-way variance, that
variance is used. The interval is $\hat\theta \pm 1.96\, w \sqrt{V}$, where $w$ is a factor set by the blind
validation. Box~S1 of Online Resource 1 states the complete inference contract, including the resampling
of the screening metrics. A product-weight bootstrap was rejected because it inflates the variance of papers that are singletons in G and
R \citep{owen2007pigeonhole}. Applying the inclusion-exclusion formula to bootstrap
variances of a nonlinear estimator is a calibrated hybrid. Its validity here rests on the blind validation, not on the
theorem of \citet{cameron2011multiway}. Multiway inference can also fail when the variance component of a factor
vanishes \citep{menzel2021bootstrap}, and the conditions for it are not proved here.

An analysis is dependence-limited if one cluster of J, G or R holds more than a third of the exposed positives, if no calibrated batch level covers the
observed batch share, or if the estimand is not validated. A dependence-limited analysis is reported with counts, rates,
its point estimate and the interval at $w = 1$ labelled ``not validated'', and with no decision or claim.

\subsection{Blind validation and amendments}\label{sec:validation}\label{sec:amend}
Before the traces of this study were joined to labels from after $T_0$, the complete post-join procedure was validated on simulated
genuine Mantel-Haenszel nulls on the frozen structure, in which every paper of a stratum has the same chance of becoming
a positive (Online Resource 1, Sect.~S1). It is blind in this sense only, since the author knew the labels
from earlier studies (Sect.~\ref{sec:design}). The simulated notices carry random effects of journals, coordination
groups, ORCID authors, publishers and papers, and batches imitate publisher sweeps and investigations. Their dates,
classes and batch sizes follow the marginals of the earlier study's positives, which were the only label inputs to the
simulation. Three scenarios vary the effects and the notice rate at several batch levels, and the observed share of
positives in multi-paper episodes selects the level after the join. The validation sets a widening factor
$w$ for A1, the two class-specificity differences of A3 and the two primary screening comparisons of A4. Every other
interval is descriptive. The descriptive intervals of the association analyses use A1's factor, and the descriptive
screening metrics have percentile intervals (Sect.~\ref{sec:posthoc}).

The acceptance rules were fixed in advance. Each validation used fresh datasets under frozen settings, and every cell of
scenario and batch level needed 500 decision-eligible intervals. At least 93\% of them had to cover the null value, and
for A1 at most 4\% could lie entirely above 1, the one-sided error behind the decision rule (nominally 2.5\%). A cell
with at most 1 decision-eligible interval in 500 datasets was report-bounded.

There were three rounds (Online Resource 1, Sect.~S1, Fig.~S2 and Table~S1).
Version 1 failed A1, because in four cells 4.2\% to 5.2\% of the intervals lay entirely above 1, although coverage
passed. Amendment 1 calibrated A1's factor on both errors and failed in two cells of scenario (c), with 4.6\% and 5.6\%
above 1. Amendment 2, declared final for A1, added calibration datasets to scenario (c), applies one factor,
$w_{\mathrm{A1}}$~=~1.35, at every level and passed in all nine cells. Further datasets gave the power of the complete
procedure (Online Resource 1, Table~S2). Both screening comparisons met the pre-specified zero-target
simulation criteria in every cell of version 1, as an exact-null validation without batches and as stress checks with
batches (Online Resource 1, Table~S3). The A3 differences were report-bounded in every cell, so A3 is
never reported with an interval.

Both amendments followed the blind validation and preceded any join of the traces to labels from after $T_0$. Each
was reviewed once by the AI reviewer of Sect.~\ref{sec:design} before it was applied. The analyses that use A1's
factor (A1, A2, A5, the positive control and the robustness analyses) carry the label ``post hoc relative to frozen v1;
specified in pre-label-join Amendments 1 and 2 following the blind validation'', and the tables and figures mark them
with a dagger ($\dagger$).

\subsection{Secondary analyses}\label{sec:secondary}
All secondary analyses were pre-specified and are descriptive. A2 applies the A1 estimator to the other traces and to T1
at least 2. A3 repeats A1 by outcome class. Specificity would be claimed only if the log OR of
the paper-mill class (or the referencing or peer-review class) minus that of the honest-error-only class had an interval
above 0. A4 ranks the evaluation population by (i) CS, with ties broken by T1s and then T2, (ii) T1s, (iii) S1, with ties
broken by S2 as in the earlier study, and (iv) B, and by the midrank averages of (v) CS and S1, (vi) S1 and B and (vii)
CS, S1 and B. Remaining ties are broken by a hash. The metrics are precision and lift among the
top 1,000 and 10,000 papers, recall among the top 10,000 and average precision. The two primary screening comparisons
are the differences in precision among the top 10,000 between (v) and (iii) and between (vii) and (vi), paired through
shared bootstrap weights. A5 adds S1 dose strata (0, 1, 2, 3 to 4, at least 5) to the primary analysis and restricts it
to papers with S1~=~0. The positive control, S1 at least 1, checks that the design can detect the association with later
retraction that the earlier study found. The
cohorts overlap, so it cannot replicate that association independently.

A6 describes coordinated citing patterns. A6(a) permutes publication months 20 times among the eligible papers with a
month, within journal $\times$ publication year, and counts T1 pairs under each permutation. This timing comparison is
conditional on the observed reference overlap, is not a bipartite null model and calls no pair or group anomalous. A6(b) counts for each receiving journal its qualifying citations, the distinct pairs of a citing paper and a
rare target that is a shared rare target of at least one T1 pair of the citing paper. The 20 journals with the most are
listed with their Clarivate suppression status. A6(c) classes T1 groups as lying within one issue, within one journal
but not established within one issue, or across journals. Fourteen pre-specified robustness analyses of A1 vary the rarity threshold, the number of shared
targets, the windows, the population, the strata and the outcome cut-off, and one drops publisher retraction waves
(Online Resource 1, Sect.~S3).

\subsection{Post hoc analyses}\label{sec:posthoc}
The following analyses were added after the evaluation run, in response to pre-submission reviews of the manuscript by
an AI assistant (Sect.~\ref{sec:ai}). None was specified, and the text and tables mark their results with a double
dagger ($\ddagger$).
\begin{enumerate}
\item The flow of the pairs with at least 3 shared rare targets through the exclusions (Sect.~\ref{sec:res-pop}).
\item The totals of the other-misconduct class of A3, which the evaluation run had not stored. A later run with the
evaluation code recomputed them and reproduced every stored count it recomputed.
\item Percentile intervals for the descriptive screening metrics, from the one-way cluster bootstrap with the largest
variance among J, G and R and the replicates of the evaluation run, because Wald intervals of small counts extended
below 0.
\item Ranking (viii), which breaks the ties of S1 by CS and then, as (iii) does, by S2 and the hash. It differs from
(iii) only in CS and is compared with (iii) like the primary comparisons.
\item For the journals of Table~\ref{tab:beneficiaries}, the qualifying citations from the same journal and the share
of qualifying citations among all citations received.
\item A count of the T1s pairs whose DOIs differ only by a language marker, and A1 recounted without them.
\item A coding of why the two papers of a T1s pair share rare references, from bibliographic metadata and a list of
reasons fixed before coding (Online Resource 1, Sect.~S5). It covered a random sample of 150 T1s pairs and all 6 pairs
of the journal with the largest share in Table~\ref{tab:beneficiaries}, and a later count showed that these 6 are T1
pairs.
\item Inside the journal-year strata that robustness variant (h) drops, the exposed positives of A1 and the rates of
exposed and unexposed papers, computed from the differences between the stored counts of A1 and of (h).
\end{enumerate}

\subsection{Reporting rules}\label{sec:reporting}
No per-paper scores, flags or ranks for papers that were not retracted are reported or
released, and results are given for groups of papers and for journals only. A paper that was not retracted and carries
a trace shows a coordinated citing pattern, a description of its citations and not a judgement of its authors. Journals are named only as receivers of qualifying citations in A6(b), with their public
Clarivate status. Retraction is not treated as proof of misconduct, and retracted papers are not listed.

\subsection{Computation}\label{sec:computation}
The traces, the validation and the evaluation ran on a cloud virtual machine with DuckDB \citep{raasveldt2019duckdb},
NumPy, SciPy, igraph and leidenalg. Every run recorded its configuration, code hashes and results with checksums, and a
script mapped every number in this article to the run and field that produced it. Online Resource 1 lists the runs
behind each table and figure. The code was unit-tested on synthetic data against brute-force implementations before
each official run.

\subsection{Use of generative AI}\label{sec:ai}
GitHub Copilot CLI with Anthropic Claude models (Claude Opus 5.5) was used for code, analysis orchestration, first
drafts and revisions. Agents of the same assistant reviewed the specification, its amendments (Sect.~\ref{sec:design}) and drafts of
the manuscript, and they coded the pairs of Sect.~\ref{sec:posthoc}. Claude (Anthropic), used separately from the
coding assistant, reviewed the manuscript before submission, and the post hoc analyses of Sect.~\ref{sec:posthoc}
respond to its reviews. The author directed all
design decisions and reviewed and revised all text and results.
\section{Results}\label{sec:results}

\subsection{Populations and traces}\label{sec:res-pop}
Of 31,464,435 biomedical graph nodes, 10,741,850 had a publication year from 2015 to 2023 and a journal, and 10,510,443
of these had at least one reference (Online Resource 1, Fig.~S1). This scoring set Q holds 438,292,571
reference rows in 25,414 journals from 1,842 publishers. A publication month was known for 84.5\% of its papers from
2015 and for 95.1\% of those from 2023. In Q, 1,325,116 papers were flagged as reviews, guidelines or errata, 6,858,990
had at least one ORCID author, and 9,185,327 were eligible.

Before exclusions, 49,812 pairs of papers shared at least 3 rare targets. Of these pairs, 12,493 were same-team pairs,
1,581 were records of the same work and 1,972 had near-identical titles, and these groups overlap. None of them counts as
a partner, and neither does a review, guideline or erratum. Taken in turn, the exclusions removed 24,995 pairs with a
review, guideline or erratum, then 602 records of one work, 7,810 same-team pairs and 158 pairs with near-identical
titles, which left the 16,247 T1s pairs$^{\ddagger}$. Duplicate records formed 64,463 multi-paper works with 135,259
papers, the largest with 8 papers. Every exposure was rare
(Table~\ref{tab:traces}). The primary exposure E1s marked 29,020 of the 9,185,327 eligible papers. Its coordination
groups were small. Of them, 13,356 held an exposed eligible paper, and none held more than 40 exposed papers.

After the label join, 14,593 papers of Q were in R0. Once these, the reviews, guidelines and errata, and the papers whose
Meta type was not journal article were removed, the evaluation population had 9,111,409 papers in 21,677 journals, and
8,242,927 of them had a month. In Q, 4,323 papers had a first notice in the outcome window, and none of them was
reinstated by $F^*$. The evaluation population held 3,917 positives (3,755 with a month) in 551,950 strata, a base rate
of 4.30 per 10,000. The positives formed 1,708 retraction episodes. The largest episode had 249 positives, and 2,747
positives were in episodes of two or more papers, an observed batch share of 0.701.

\subsection{Power of the complete procedure}\label{sec:res-validation}
The blind validation of Sect.~\ref{sec:validation} accepted A1 with the single factor $w_{\mathrm{A1}}$~=~1.35. Both
screening comparisons of A4 met the pre-specified zero-target simulation criteria in every cell, in the exact-null
validation without batches and in the batched stress checks (Online Resource 1, Sect.~S1). Control of the one-sided error cost power. Under version 1,
the interval rule alone had 80.4\% power at an OR of 2 in scenario (b) at level 0. With $w_{\mathrm{A1}}$~=~1.35, the
power of the complete procedure at an OR of 2 ranged from 36.0\% to 61.2\% across the nine cells, and it was 57.0\%
(95\% Clopper-Pearson interval \citep{clopper1934} 52.5\% to 61.4\%) in scenario (b) at level 0 (Online Resource 1,
Table~S2). At an OR of 3 it ranged from 81.2\% to 98.6\%. Power at an OR of 2 was below 0.8 in every
cell.

\subsection{Primary analysis}\label{sec:res-primary}
\begin{figure*}[tp]
\centering
\includegraphics[width=\textwidth]{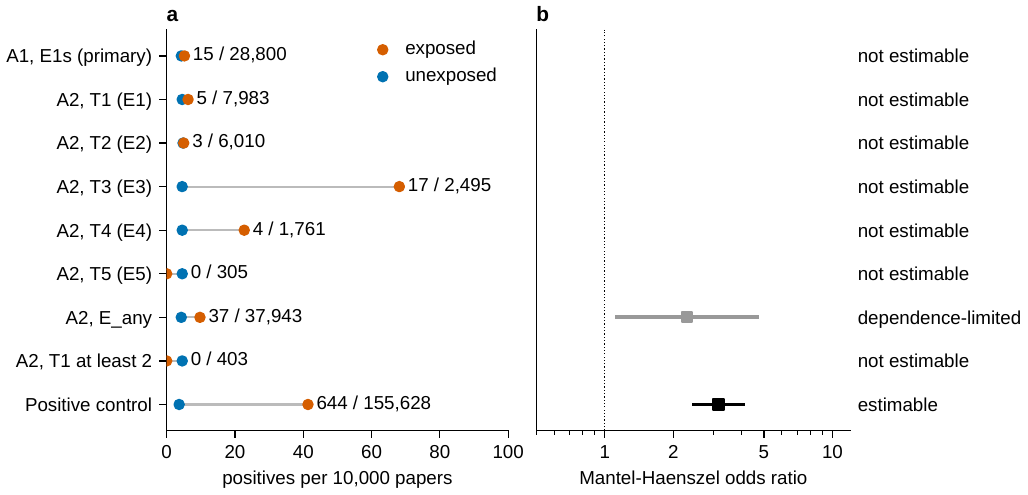}
\caption{Association analyses in the evaluation population (9,111,409 papers, 3,917 positives). (a) Positives per
10,000 exposed and unexposed papers, labelled with exposed positives over exposed papers. (b) Mantel-Haenszel odds
ratios within journal $\times$ year $\times$ reference-count decile, drawn only where the specification allows a ratio,
with the status of each analysis on the right. A ratio needs at least 10 exposed positives in at least 10 journals,
groups and episodes, so the decision of A1 is not estimable. The positive control, a check of the design, is estimable and has an
interval with A1's factor (w~=~1.35, descriptive). E\_any is dependence-limited and has the interval at w~=~1, labelled
not validated, with no claim. A2 T1s is the A1 analysis, and traces that need a month use the papers with a month.
Intervals with A1's factor are post hoc relative to frozen version 1 (Sect.~\ref{sec:validation})}
\label{fig:forest}
\end{figure*}

The observed batch share of 0.701 is below the level-0 bounds of A1 (0.766) and A4 (0.728), so level 0 was selected, with
$w_{\mathrm{A1}}$~=~1.35 for A1 and $w$~=~1.00 for A4. Level 0 adds no simulated batches, but its simulated positives
still form multi-paper episodes, through shared ORCID authors and through notices of one publisher on one date, which
are common because notice dates are concentrated (Online Resource 1, Sect.~S1). Of the 28,800 exposed papers of the evaluation population, 15
were positives, 5.21 per 10,000 against 4.30 among unexposed papers (Table~\ref{tab:assoc}, Fig.~\ref{fig:forest}). All
15 lay in contributing strata. Only 558 of the 551,950 strata, with 439,388 papers, had both exposed and unexposed papers
and a positive. The 15 exposed positives fell in 9 journals, 13 coordination groups and 12 retraction episodes. The
specification requires at least 10 of each, so A1 is not estimable, and its decision is ``not estimable''. As the rule
requires, no ratio is reported. One journal held 33.3\% of the exposed positives, one group 13.3\% and one episode
20.0\%. Had A1 been estimable with an interval that included 1, the power of 57.0\% at an OR of 2 would have made the
result ``inconclusive''.

\subsection{Other traces}\label{sec:res-a2}
Apart from E\_any, no trace passed the count rule (Table~\ref{tab:assoc}). Lockstep groups stood out in counts. Of the
2,495 evaluation papers in a lockstep group, 17 were positives, 68.14 per 10,000 against 4.54 among unexposed papers with a month.
These 17 positives fell in only 4 journals, 7 coordination groups and 8 retraction episodes, so E3 is not estimable.
Papers in burst cells (E4) included 4 positives among 1,761 papers (22.71 against 4.55 per 10,000), in 3 journals.
Near-identical reference lists across journals (E2) marked 3 positives among 6,010 papers (4.99 against 4.80), and
partners within 3 months (E1) marked 5 among 7,983 (6.26 against 4.55). None of the 305 papers with a T1 component
across at least 3 journals (E5), and none of the 403 papers with at least two T1 partners, was a positive.

E\_any marked 37 positives among 37,943 papers (9.75 against 4.28 per 10,000), in 13 journals, 25 groups and 23
episodes. It passed the count rule but is dependence-limited, because one journal holds 35.1\% of its exposed positives.
Its Mantel-Haenszel OR is 2.289, with an interval at $w$~=~1 of 1.126 to 4.655 that is labelled not validated. No claim
is made from it.

\begin{table*}[tp]
\caption{Association analyses for the primary exposure (A1), the other traces (A2) and the positive control. Rates are
positives per 10,000 papers. A ratio is shown only where the specification allows one. $^{\dagger}$Decision or
interval uses A1's factor, post hoc relative to frozen version 1 (Sect.~\ref{sec:validation})}
\label{tab:assoc}
\scriptsize\setlength{\tabcolsep}{2.4pt}
\begin{tabular*}{\textwidth}{@{\extracolsep\fill}lrrrrcrrl@{}}
\toprule
Exposure & Papers & Positives & Exposed & \makecell[r]{Exposed\\positives} & J, G, R$^{a}$ &
\makecell[r]{Rate\\exposed} & \makecell[r]{Rate\\unexposed} & Status\\
\midrule
E1s (A1, primary)$^{\dagger}$ & 9,111,409 & 3,917 & 28,800 & 15 & 9, 13, 12 & 5.21 & 4.30 & not estimable\\
E1 (T1) & 8,242,927 & 3,755 & 7,983 & 5 & 4, 4, 5 & 6.26 & 4.55 & not estimable\\
E2 (T2) & 8,020,656 & 3,847 & 6,010 & 3 & 3, 3, 3 & 4.99 & 4.80 & not estimable\\
E3 (T3, lockstep) & 8,242,927 & 3,755 & 2,495 & 17 & 4, 7, 8 & 68.14 & 4.54 & not estimable\\
E4 (T4, bursts) & 8,242,927 & 3,755 & 1,761 & 4 & 3, 3, 4 & 22.71 & 4.55 & not estimable\\
E5 (T5) & 8,242,927 & 3,755 & 305 & 0 & 0, 0, 0 & 0.00 & 4.56 & not estimable\\
T1 at least 2 & 8,242,927 & 3,755 & 403 & 0 & 0, 0, 0 & 0.00 & 4.56 & not estimable\\
E\_any & 9,111,409 & 3,917 & 37,943 & 37 & 13, 25, 23 & 9.75 & 4.28 & \makecell[l]{dependence-\\limited$^{b}$}\\
Positive control (S1)$^{\dagger}$ & 9,111,409 & 3,917 & 155,628 & 644 & 188, 638, 414$^{c}$ & 41.38 & 3.65 & estimable$^{d}$\\
\botrule
\end{tabular*}
\footnotetext{Evaluation population. Traces that need a month use the papers with a
month, and E2 uses the papers with at least 10 references. Strata are journal $\times$ publication year $\times$
reference-count decile}
\footnotetext[a]{Distinct journals (J), coordination groups (G) and retraction episodes (R) of the exposed positives in
contributing strata. A ratio needs at least 10 exposed positives and at least 10 of each. The positive control is S1 at
least 1, citing a paper retracted by $T_0$}
\footnotetext[b]{One journal holds 35.1\% of the exposed positives. OR 2.289, interval at $w$~=~1 of 1.126 to 4.655,
labelled not validated, no claim}
\footnotetext[c]{For the 638 exposed positives in contributing strata}
\footnotetext[d]{OR 3.159 (2.458 to 4.059) with A1's factor $w$~=~1.35, descriptive. Robins-Breslow-Greenland interval
2.870 to 3.478}
\end{table*}

\subsection{Retraction classes}\label{sec:res-a3}
The evaluation population held 388 positives in the paper-mill class, 1,180 in the referencing or peer-review class,
1,925 in the other-misconduct class$^{\ddagger}$ and 237 in the honest-error-only class (Online Resource 1,
Table~S5). The classes overlap. Among the 28,800 papers exposed to E1s, 2, 11, 6 and 2 positives fell in
these classes. The totals of the other-misconduct class come from a later run with the evaluation code, because the
evaluation run had stored only its exposed positives in contributing strata. Among the 6,010 papers exposed to E2, 0, 1,
1 and 0 positives fell in the four classes. No class is estimable under either exposure. In the
referencing or peer-review class, the 11 exposed positives of E1s fell in 6 journals, with rates of 3.819 per 10,000
among exposed papers and 1.287 among unexposed papers. No specificity is claimed, because the class differences were
report-bounded in the validation and are never reported with an interval.

\subsection{Screening and added value}\label{sec:res-screen}
\begin{figure*}[tp]
\centering
\includegraphics[width=\textwidth]{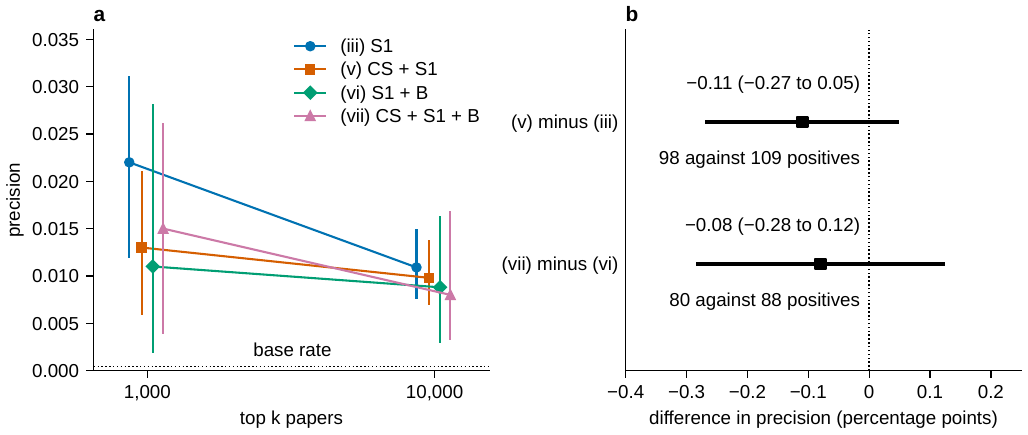}
\caption{Screening (A4). (a) Precision among the top 1,000 and 10,000 papers for the four rankings of the primary
comparisons, with percentile intervals$^{\ddagger}$ (post hoc, Sect.~\ref{sec:posthoc}). The dotted line is the base
rate of 4.30 per 10,000. Lines join k~=~1,000 and 10,000, the only two values of k that were computed. (b) The two
primary comparisons, which met the pre-specified zero-target simulation criteria, shown as the change in precision among the top 10,000 when the coordination composite CS is added
to S1, and to S1 and B, in percentage points (100 times the difference in precision), with the positives among the two
top 10,000 and the validated intervals}
\label{fig:screen}
\end{figure*}

Ranked alone, the coordination composite CS had a precision of 0.0020 among the top 1,000 papers and of 0.0005 among
the top 10,000, close to the base rate of 4.30 per 10,000 (Table~\ref{tab:screen}). Its lift among the top 10,000 was 1.2 (percentile
interval$^{\ddagger}$ 0.0 to 2.6, Online Resource 1, Table~S6). S1 alone had a precision of 0.0220 and 0.0109, a lift
of 25.4 among the top 10,000. The ranking that adds CS to S1 held 98
positives among its top 10,000, against 109 for S1 alone, a difference in precision of $-0.0011$ (95\% interval
$-0.0027$ to 0.0005). Adding CS to the rank average of S1 and B gave $-0.0008$ ($-0.0028$ to 0.0012), with 80 against
88 positives. Both comparisons met the pre-specified zero-target simulation criteria and are eligible, and both intervals
include 0. In these specified
comparisons, adding the coordination composite gave no detectable gain over S1 at 10,000 papers
(Fig.~\ref{fig:screen}).

The rank average of comparison (v) favours papers flagged by both signals. CS was 0 for 99.58\% of the evaluation
population, so averaging midranks put the 626 papers with both CS and S1 at least 1 first, 5 of them positives, and then
followed the order of S1. The top 10,000 of (v) were these 626 papers and 9,374 with S1 only. Ranking (viii)$^{\ddagger}$
used CS only to break ties within each level of S1, before S2 and the hash that (iii) also uses, so the two rankings
differ only in CS. The cut at 10,000 papers falls inside the 14,776 papers with S1~=~2,
of which 70 had CS at least 1, and none of these 70 was a positive. Ranking (viii) held 108 positives among its top
10,000, against 109 for S1 alone (difference $-0.0001$, percentile interval $-0.0003$ to 0.0000), and 22 against 22 among
the top 1,000. Used either way, CS added nothing measurable to S1.

The added value of the primary exposure over S1 (A5) could not be estimated. With S1 dose strata added, the 14 exposed positives in contributing
strata fell in 8 journals. Among papers with S1~=~0, 11 of the 28,406 exposed papers were positives (3.87 against 3.65
per 10,000), also in 8 journals. Neither form is estimable.

The positive control, a check that the design can detect a known association, was estimable. Of the 155,628 papers that
cited a paper retracted by $T_0$,
644 were positives (41.38 against 3.65 per 10,000). The 638 exposed positives in contributing strata fell in 188
journals, 638 groups and 414 episodes, and the OR was 3.159 (2.458 to 4.059, with A1's factor, descriptive). Its
Robins-Breslow-Greenland interval was 2.870 to 3.478. The cohort overlaps that of the earlier study, so this result is
not independent evidence for that signal.

\begin{table*}[tp]
\caption{Screening of the evaluation population (A4). Precision is the share of positives among the top $k$ papers.
The base rate is 4.30 per 10,000. The two primary comparisons met the pre-specified zero-target simulation criteria and
have their validated intervals (A4's factor, $w$~=~1.00). The single rankings are descriptive and have percentile
intervals$^{\ddagger}$}\label{tab:screen}
\footnotesize
\begin{tabular*}{\textwidth}{@{\extracolsep\fill}llll@{}}
\toprule
Ranking & Precision, top 1,000 & Precision, top 10,000 & Average precision\\
\midrule
(i) CS & 0.0020 (0.0000 to 0.0060) & 0.0005 (0.0000 to 0.0013) & 0.00049 (0.00036 to 0.00063)\\
(ii) T1s & 0.0000 (degenerate$^{a}$) & 0.0003 (0.0000 to 0.0007) & 0.00043 (0.00032 to 0.00055)\\
(iii) S1 & 0.0220 (0.0120 to 0.0310) & 0.0109 (0.0077 to 0.0148) & 0.00175 (0.00126 to 0.00245)\\
(iv) B & 0.0000 (0.0000 to 0.0000) & 0.0003 (0.0000 to 0.0102) & 0.00259 (0.00162 to 0.00526)\\
(v) CS and S1 & 0.0130 (0.0060 to 0.0210) & 0.0098 (0.0070 to 0.0137) & 0.00154 (0.00114 to 0.00210)\\
(vi) S1 and B & 0.0110 (0.0020 to 0.0280) & 0.0088 (0.0030 to 0.0162) & 0.00353 (0.00214 to 0.00564)\\
(vii) CS, S1 and B & 0.0150 (0.0040 to 0.0260) & 0.0080 (0.0033 to 0.0167) & 0.00346 (0.00213 to 0.00532)\\
(viii) S1, ties by CS$^{\ddagger}$ & 0.0220 (0.0120 to 0.0310) & 0.0108 (0.0075 to 0.0151) & 0.00178 (0.00131 to 0.00255)\\
\midrule
\multicolumn{4}{@{}l}{Difference in precision among the top 10,000}\\
(v) minus (iii) & \multicolumn{3}{l}{$-0.0011$ ($-0.0027$ to 0.0005), 98 against 109 positives, primary, eligible}\\
(vii) minus (vi) & \multicolumn{3}{l}{$-0.0008$ ($-0.0028$ to 0.0012), 80 against 88 positives, primary, eligible}\\
(viii) minus (iii)$^{\ddagger}$ & \multicolumn{3}{l}{$-0.0001$ ($-0.0003$ to 0.0000), 108 against 109 positives, descriptive}\\
\botrule
\end{tabular*}
\footnotetext{Ranking (i) breaks its ties by T1s and then T2, and ranking (iii) by S2, as in the earlier study. Rank
averages (v) to (vii) average the midranks of their components. Ranking (viii) orders by S1 and breaks its ties by CS
and then, as (iii) does, by S2, so the two differ only in CS. Remaining ties are broken by a hash. Percentile intervals are the 2.5th and 97.5th
percentiles of the one-way cluster bootstrap with the largest variance among journals, groups and episodes. Lift and
recall are in Online Resource 1, Table~S6. $^{\ddagger}$Post hoc (Sect.~\ref{sec:posthoc})}
\footnotetext[a]{Degenerate (all bootstrap variances 0), not informative. No positive fell among the top 1,000}
\end{table*}

\subsection{Synchrony, spread and beneficiaries}\label{sec:res-a6}
\begin{figure*}[tp]
\centering
\includegraphics[width=\textwidth]{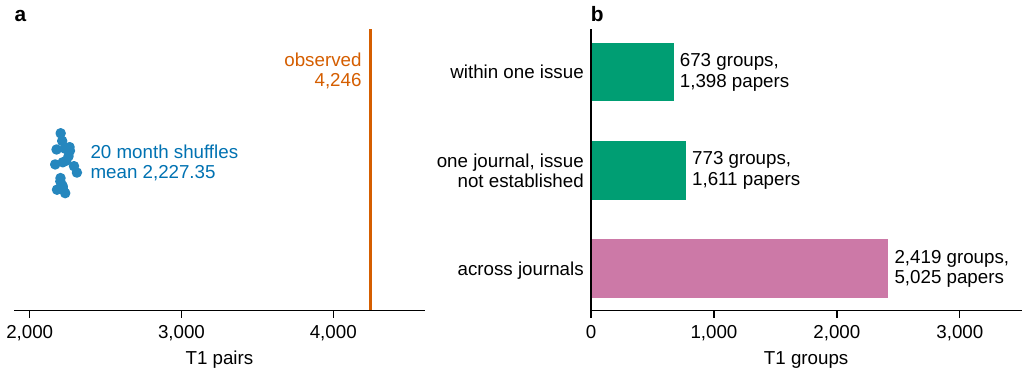}
\caption{Synchrony and spread of T1 pairs (A6, descriptive). (a) Observed T1 pairs (line) against 20 shuffles of
publication months (points) among the eligible papers with a month, within journal and publication year (seeds
20261129 to 20261148). Publication month is a proxy for the timing of citing. The shuffles keep the observed reference
overlap, so this is not a bipartite null model, and no pair or group is called anomalous. Vertical positions of the
shuffle points are display jitter. (b) T1 groups (components of T1 pairs) of eligible papers of Q within one issue,
within one journal but not established within one issue (members in several issues, or an issue missing), and across
journals}
\label{fig:synchrony}
\end{figure*}

Pairs with shared rare targets were closer in publication month, a proxy for the timing of citing, than month shuffles
would give. Under 20 permutations of
publication months within journal and year, the number of T1 pairs averaged 2,227.35 (range 2,168 to 2,311), against
4,246 observed, 1.91 times the shuffled mean (Fig.~\ref{fig:synchrony}a). This descriptive comparison of timing is
conditional on the observed reference overlap. Items of one issue and companion papers of one team also share a month,
and the shuffles split them up, so the excess does not distinguish coordination from such structure
(Sect.~\ref{sec:disc-main}). Of the T1 groups, 673 (1,398 papers) lay within one issue, 773 (1,611
papers) lay within one journal but were not established within one issue, and 2,419 (5,025 papers) spanned journals
(Fig.~\ref{fig:synchrony}b). A group counts as within one issue only if every member has a recorded issue and all
members share it, so the second class holds groups across issues and groups with a missing issue. These counts use the
eligible papers of Q, before the evaluation exclusions, so they hold the 8,034 T1-exposed papers of
Table~\ref{tab:traces}, not the 7,983 exposed papers of the E1 analysis.

The evaluation population sent 29,019 qualifying citations. Table~\ref{tab:beneficiaries} lists the 20 journals that
received the most. They include two large multidisciplinary journals (ranks 1 and 3), two bioethics journals, two
taxonomy journals, a journal of mitochondrial genome resources and a journal of science and mathematics education. One
of them, Zootaxa, is on a public Clarivate suppression list (JCR year 2019). For 18 of the 20 journals, the qualifying
citations were at most 1.21\% of all the citations they received from the evaluation population$^{\ddagger}$. The two
exceptions are the Canadian Journal of Science, Mathematics and Technology Education, with 25.07\%, and the Journal der
Deutschen Dermatologischen Gesellschaft (JDDG), with 1.56\%. The Canadian journal received 90 of its 359 citations from
the evaluation population as qualifying citations. All 90 came from 12 papers of that journal. They formed 6 pairs,
each within one issue, and all 6 were T1 pairs, the pairs that define qualifying citations$^{\ddagger}$. Coded like the
hand-check sample (Sect.~\ref{sec:res-posthoc}), each of the 6 pairs joined the
English and French versions of one editorial$^{\ddagger}$. Of the 48 rare targets that the pairs shared, 45 were papers
of the journal itself. Each of these is cited by both versions of an editorial, which gives the 90 qualifying
citations. JDDG publishes German
versions of its articles as separate records whose DOI adds the suffix \_g. Neither the DOI rule nor the title rule of
the work definition joins such versions. Of the 90 T1 pairs within JDDG, 89 joined an article with its German
version$^{\ddagger}$.
Without them, JDDG would receive 8 qualifying citations instead of 214 and fall from rank 2 to rank 791, and the other 19
journals would stay in the top 20. In 12 of the 20 journals, most qualifying citations came from papers of the same
journal, as editorial packages, theme issues and commentaries would produce (Online Resource 1, Sect.~S5).

\begin{table*}[tp]
\caption{The 20 journals that received the most qualifying citations (A6(b)), with their public Clarivate status.
Qualifying citations come from coordinated citing patterns. They say nothing about any single citing paper or about the
conduct of the receiving journal. The counts from the same journal and the shares are post hoc$^{\ddagger}$
(Sect.~\ref{sec:posthoc})}\label{tab:beneficiaries}
\scriptsize\setlength{\tabcolsep}{2.6pt}
\begin{tabular*}{\textwidth}{@{\extracolsep\fill}r>{\raggedright\arraybackslash}p{128pt}lrrrrl@{}}
\toprule
Rank & Journal (ISSN Portal title) & ISSN & \makecell[r]{Qualifying\\citations} & \makecell[r]{From the\\same journal$^{\ddagger}$} &
\makecell[r]{All\\citations$^{a}$} & \makecell[r]{Share\\(\%)$^{\ddagger}$} & \makecell[l]{Clarivate\\suppression}\\
\midrule
1 & Scientific reports & 2045-2322 & 223 & 46 & 1,796,942 & 0.01 & no\\
2 & Journal der Deutschen Dermatologischen Gesellschaft$^{b}$ & \makecell[tl]{1610-0379\\1610-0387} & 214 & 208 & 13,755 & 1.56 & no\\
3 & PloS one & 1932-6203 & 168 & 6 & 3,823,906 & $<$0.01 & no\\
4 & Cur\={e}us & 2168-8184 & 153 & 116 & 41,862 & 0.37 & no\\
5 & International journal of environmental research and public health & \makecell[tl]{1660-4601\\1661-7827} & 146 & 28 & 350,773 & 0.04 & no\\
6 & Frontiers in psychology & 1664-1078 & 137 & 81 & 242,066 & 0.06 & no\\
7 & Mitochondrial DNA. Part B. Resources & 2380-2359 & 127 & 63 & 10,534 & 1.21 & no\\
8 & American journal of bioethics & \makecell[tl]{1526-5161\\1536-0075} & 124 & 114 & 15,519 & 0.80 & no\\
9 & Journal of adolescent health & 1054-139X & 106 & 102 & 113,168 & 0.09 & no\\
10 & Biophysical reviews & \makecell[tl]{1867-2450\\1867-2469} & 104 & 104 & 10,449 & 1.00 & no\\
11 & EFSA journal & 1831-4732 & 98 & 95 & 44,070 & 0.22 & no\\
12 & Journal of medical ethics & \makecell[tl]{0306-6800\\1473-4257} & 94 & 80 & 26,871 & 0.35 & no\\
13 & International journal of molecular sciences & 1422-0067 & 92 & 18 & 603,522 & 0.02 & no\\
14 & Canadian journal of science, mathematics and technology education & \makecell[tl]{1492-6156\\1942-4051} & 90 & 90 & 359 & 25.07 & no\\
15 & ZooKeys & \makecell[tl]{1313-2970\\1313-2989} & 86 & 72 & 17,419 & 0.49 & no\\
16 & BMJ case reports & 1757-790X & 82 & 1 & 45,322 & 0.18 & no\\
17 & Zootaxa & \makecell[tl]{1175-5326\\1175-5334} & 81 & 26 & 52,280 & 0.15 & yes (JCR 2019)\\
18 & Lancet & 0140-6736 & 72 & 0 & 2,633,391 & $<$0.01 & no\\
19 & Canadian journal of anesthesia & \makecell[tl]{0008-2856\\0832-610X\\1496-8975} & 65 & 59 & 37,588 & 0.17 & no\\
20 & Philosophical transactions - Royal Society. Biological sciences & \makecell[tl]{0962-8436\\1471-2970} & 64 & 64 & 209,270 & 0.03 & no\\
\botrule
\end{tabular*}
\footnotetext{A qualifying citation is a distinct pair of a citing paper of the evaluation population and a rare target
that is a shared rare target of at least one T1 pair of the citing paper. The share is qualifying citations over all
citations. Titles are those the ISSN Portal \citep{issn2026portal} gives for the last ISSN listed, retrieved on 1
December 2026, without parenthetical qualifiers. Suppression status from the public Clarivate lists compiled for the
earlier audit \citep{arjomandi2026stacking}}
\footnotetext[a]{All citations that the journal received from the evaluation population}
\footnotetext[b]{All but 8 of its qualifying citations came from T1 pairs that join an article with its German version,
whose DOI adds the suffix \_g (Sect.~\ref{sec:res-a6})}
\end{table*}

\subsection{Robustness}\label{sec:res-robust}
Three variants were estimable and not dependence-limited (Online Resource 1, Table~S4). With rare targets
at in-degree at most 10 (b), 146 of 261,728 exposed papers were positives, in 54 journals, and the OR was 1.166 (0.804
to 1.689). With reviews, guidelines and errata included (e), the OR was 1.379 (0.675 to 2.814), and with same-team pairs
counted (f), it was 1.316 (0.692 to 2.502). All three intervals include 1, and all three are descriptive. With
$T_0'$~=~30 September 2023 (g), the analysis passed the count rule but was dependence-limited, because one retraction
episode held 58.3\% of its exposed positives (OR 1.222, interval at $w$~=~1 of 0.750 to 1.992, not validated). Variants
(a), (c), (h), (i), (j), (k), (l), (m) and (n) were not estimable, and (a) had no exposed positive. Variant (d) did not
apply, because E1s has no month window. Dropping the retraction-wave strata (h) removed 138 journal-year strata with
260,885 papers and 1,080 positives. The 5 exposed positives that remained gave 1.81 per 10,000, against 3.21 among
unexposed papers. With partners restricted to other journals (l), 7 of 21,216 exposed papers were positives (3.30
against 4.30 per 10,000).

\subsection{Post hoc checks of the traces}\label{sec:res-posthoc}
A random sample of 150 of the 16,247 T1s pairs was coded by why the two papers share rare references$^{\ddagger}$
(Online Resource 1, Sect.~S5 and Table~S7). A benign reason was evident for 148 pairs. In 58, the two
papers shared at least one author name, 44 of them two or more, so they most likely came from one team that the ORCID
rule missed. In 35, different teams wrote on the same narrow topic, and in 31, case reports or case series described the
same rare condition. Eight pairs were linked items, such as an editorial or commentary and the article it discusses, 8
were taxonomic or mitochondrial genome papers on related organisms, 5 were one article in two languages, and 3 were items
of one issue. No pair came from a regulatory template series. For 2 pairs no benign reason was evident, and their two
papers had unrelated topics. Duplicate records also shaped the trace. In 10 pairs, two of the shared targets had the
same title, and 6 pairs reached three shared targets only through such repeats.

Versions of one article in two languages escape the work rule when their DOIs and titles differ. Pairs whose DOIs differ
only by a language marker numbered 101 of the 16,247 T1s pairs$^{\ddagger}$, 94 of them in JDDG. Without these pairs,
28,598 papers of the evaluation population remained exposed to E1s, with the same 15 exposed positives in 9 journals, so
A1 remains not estimable. The count of DOI-marker pairs is a lower bound, because the language pairs in the sample also
came from journals that give the two versions unrelated DOIs, as did all 6 pairs of the Canadian journal.
\section{Discussion}\label{sec:discussion}

\subsection{Principal findings}\label{sec:disc-main}
For the coordination signals of social-media research, translated to the citation graph, this study did not establish
an association with recorded later retraction. The primary signal, rare references shared with a paper with no shared
recorded ORCID author, flagged
28,800 papers of the evaluation population. Of these, 15 were later retracted, in 9 journals, so the pre-specified rule
withheld any ratio, and the complete procedure had 57.0\% power at an OR of 2. The result is therefore ``not
estimable'', which is weaker than ``no association''. A broader pre-specified version of the trace did allow an estimate. With rare
targets at an in-degree of at most 10, 146 exposed positives in 54 journals gave an OR of 1.166 (0.804 to 1.689,
Sect.~\ref{sec:res-robust}). This estimate is descriptive, but it is close to 1, and its interval does not reach 2. In the specified screening comparisons, adding the coordination
composite to the count of references to retracted papers gave no detectable gain in precision among the top 10,000
papers. The positive control, citing already retracted papers, was estimable, with an OR of 3.159. Its cohort overlaps
that of the earlier study, so it shows only that the design can detect a known association. Pairs with shared rare targets were closer in publication month than month
shuffles would give, and most of their groups spanned journals. This excess does not show coordination. Items of one
issue share a month, such as an editorial and the article it discusses or two language versions of one article, and so
do companion papers of one team. Shuffling months within journal and year splits such pairs up, so benign structure
alone could produce the excess. A post hoc check of 150 random flagged pairs found both kinds of pair, and an evident
benign reason for 148 of the 150. Whether such patterns mark later retraction could not be determined at this outcome
rarity.

\subsection{Why an association was not established}\label{sec:disc-why}
Three features of the citation graph can explain why no association with later retraction was established.

The first is the rarity of the outcome. Social-media studies validate their detectors against documented campaigns, and
each campaign contributes many accounts that acted together \citep{keller2020astroturfing,schoch2022coordination}. Here
the outcome is a later retraction, with a base rate of 4.30 per 10,000 papers. The primary exposure flagged 28,800
papers, so even a strong association would yield few exposed positives. Retractions also come in episodes. Of the
3,917 positives, 2,747 were in episodes of two or more papers, and the largest episode had 249. Dependence of this kind
reduces the effective sample, which is why the specification required the exposed positives to fall in at least 10
journals, groups and episodes before a ratio could be read. That rule withheld the primary estimate, and the control of
the one-sided error took further power (Sect.~\ref{sec:res-validation}). Estimating a modest association would need many
more exposed positives, or labels of problematic papers that do not depend on retraction.

The second is the number of benign sources of bibliographic coupling. Papers share rare references for ordinary reasons. Of the
49,812 pairs that shared at least 3 rare targets, 12,493 were same-team pairs, and duplicate records and near-identical
titles added more. These were excluded by design, but other benign sources remain. Of the T1 groups, 673 lay within a
single issue, where special and theme issues gather related papers. The journals that received the most qualifying
citations include two bioethics journals, two taxonomy journals and a journal of mitochondrial genome resources
(Table~\ref{tab:beneficiaries}). In fields like these, papers on related questions, species or genomes may cite the
same few, rarely cited sources. The post hoc hand-check supports this reading (Sect.~\ref{sec:res-posthoc}). Most
sampled pairs came from one team that the ORCID rule missed, from a small literature, or from case reports on one rare
condition, and in only 2 of 150 was no benign reason evident. The two journals with the largest shares in
Table~\ref{tab:beneficiaries} owe them to language versions of their own papers, English and French editorials in one
and German versions of articles in the other, not to citers elsewhere. Social-media research knows the same problem as generic duplicates \citep{shafin2026duplicates}, and
density alone does not show coordination \citep{iannucci2026detectability}. In scholarly data, a naive comparison of
flagged and unflagged units can produce spurious detectors \citep{samarek2026graph}. Rarity weighting and the exclusions
remove some benign sources. A trace built on shared rare references still inherits every reason why researchers in a
small field cite the same small literature, and authors also copy references from each other \citep{simkin2003read}.

The third is the concentration of retractions in a few journals and episodes. Retractions result from investigations by
journals and publishers, and groups of problematic articles linked by duplicated images are concentrated by publisher
and year \citep{richardson2025entities}. In this study, one journal held 33.3\% of the primary analysis's exposed
positives, and the 17 positives of the lockstep groups fell in 4 journals. One journal held 35.1\% of the exposed
positives of E\_any, and in the analysis with the earlier cut-off, one retraction episode held 58.3\%. A paper-level
trace whose exposed positives sit in a few journals cannot be separated from the investigations of those journals.
Two robustness analyses bear on this, in counts only. The first dropped the 138 journal-year strata of publisher
retraction waves, which held 260,885 papers and 1,080 of the 3,917 positives. Ten of the 15 exposed positives of the
primary analysis lay in these strata, and inside them, taken together, flagged papers were retracted more often than
other papers there, 10 of 1,189 (84.10 per 10,000) against 1,070 of 259,696 (41.20)$^{\ddagger}$. Outside them, flagged papers were retracted less often than other papers, at 1.81 against 3.21 per
10,000. With 10 and 5 exposed positives, neither comparison supports an estimate. The pattern fits flagged papers that
sit in the strata with the most retractions, a trace that picks out the affected papers inside journals already under
investigation, and a trace that uses the same evidence as the investigators. The design cannot tell these apart. In the
second analysis, partners had to lie in another
journal, the closest analogue of coordination across platforms, and the exposed rate was 3.30 per 10,000 against 4.30.

\subsection{Lockstep groups}\label{sec:disc-lockstep}
Lockstep groups are the one trace that merits a closer look. Their papers were later retracted at 68.14 per 10,000,
against 4.54 among unexposed papers, the largest difference in rates of any trace. The 17 positives, however, sit in 4
journals, 7 coordination groups and 8 retraction episodes. Such a pattern can arise from a few investigations that each
retracted several papers of one group, and the rule correctly withheld a ratio. A follow-up should test lockstep groups
on labels that do not come from the same investigations, such as a later Retraction Watch copy or papers named in
notices of a national health authority \citep{tang2026nhc}. A test of groups against a degree- and time-preserving null
of the bipartite graph of citing papers and cited targets would show whether the groups are denser than chance
\citep{silva2026null,iannucci2026detectability}. Any such follow-up should keep the reporting rules of this study. A
lockstep group of papers that were not retracted is a coordinated citing pattern, not evidence about its authors.

\subsection{Retraction reasons}\label{sec:disc-reasons}
Of the 15 exposed positives of the primary analysis, 11 were in the referencing or peer-review class, against 1,180 of
all 3,917 positives (Sect.~\ref{sec:res-a3}). The class comparison was report-bounded in the validation, so this is a
hypothesis, not a finding. Coercive citation is one mechanism that would link the trace to such retractions. Editors have pressured authors to
cite their journals \citep{wilhite2012coercive}, and some reviewers ask authors to cite the reviewers' own work
\citep{baas2019rogue}. When one person makes many authors cite the same few works, unrelated papers come to share those
references. As long as the works stay rarely cited, such papers form pairs like those of T1s. Publishers may not retract
papers for coercion alone (Sect.~\ref{sec:disc-limits}), so retraction probably catches it mainly where it comes with
other problems of peer review, such as a rogue editor or compromised peer review, both reasons in the referencing or
peer-review class. A
follow-up trace could key on the cited author instead of on rarity. This hypothesis concerns the retracted papers only
and says nothing about the journals of Table~\ref{tab:beneficiaries}.

\subsection{Relation to earlier work}\label{sec:disc-prior}
The two closest studies fit these results once their designs are taken into account. \citet{scancar2026pnas} found
that papers flagged by a text classifier in 20 cancer journals cite each other more often than other papers do, and they
suggested that reference lists may offer an additional first-line screening tool. This study tested a text-free form of that idea across
biomedicine and against later retractions, and reference-side coordination gave no detectable gain over citing already
retracted papers. Both findings can hold. Citations may flow among flagged papers while shared rare references still
fail to pick out the papers that journals later retract. Their groups also come from a classifier whose language bias
is disputed \citep{shao2026bias}, and their validation is cross-sectional, so the overlap of their flags with later
retractions is unknown.

\citet{erdogan2026farming} found groups of papers with identical reference lists around suspected boosting accounts on
ResearchGate. Their motif is the limiting case of T2, at a Jaccard similarity of 1. In the journal literature,
near-identical lists across journals were rare (4,099 pairs), and their papers held 3 positives among 6,010. A platform
on which anyone can upload papers may allow more blatant patterns than journals do.

The earlier study of links to retracted papers found that citing an already retracted paper predicted later retraction
within journal and year \citep{arjomandi2026prospective}. Here that signal is the comparator of the screening analysis
and a check of the design. It is not a finding of this study, because the two cohorts overlap. The screening comparison
is the only direct comparison of the two kinds of signal. Adding the coordination composite to S1 gave no detectable
gain among the top 10,000 papers, and using CS to break the ties of S1 did not raise its precision. The associations of
the individual coordination traces could not be estimated, so the study cannot rank them against S1. The unpublished
citation-ring study of Sect.~\ref{sec:design}, with the same graph and labels, likewise found no association for its
primary signal.

\subsection{Limitations}\label{sec:disc-limits}
The outcome labels are not new to the author. They were used in the earlier study and in three unpublished studies by
the author (Sect.~\ref{sec:design}), and the results of three of these four studies were known when the specification
was written. The study is out of sample with respect to the January 2024 graph, not with
respect to the labels. Biomedical membership and publication types come from the PubMed 2026 baseline, and OpenCitations
Meta version 7 postdates $T_0$, so the populations rest on retrospective metadata. All outcomes had occurred before the
design was fixed, so the study is a historical cohort with a time split.

The pre-specification is vouched for only by the author's own records. The specification was frozen on 30 November
2026, the evaluation ran the next day, the labels were known from earlier studies, and the specification and its
amendments were reviewed by an AI reviewer, not by an independent person. Both amendments are post hoc relative to the
frozen version 1, although they were made before any trace of this study was
joined to a post-cutoff label. They followed failed validations, which are reported. The final factor made A1's intervals conservative in the
final validation, and it lowered power. The crossed-factor variance is a calibrated hybrid. Its validity rests on the
blind validation, which simulated effects of journals, coordination groups, authors, publishers and papers, together
with sweeps and investigations. Dependence through chains of papers, or through shared authors without a joint retraction
episode, was assumed negligible, and simulated nulls cannot represent every structure of real retractions. Power at an
OR of 2 was below 0.8, so a modest association cannot be excluded. The study does not show that coordination adds
nothing.

Retraction is an incomplete and delayed outcome. Among articles linked by duplicated images, only 34.1\% had been
retracted \citep{richardson2025entities}, and the outcome window here closes less than three years after $T_0$.
Publishers may also choose not to retract papers affected by coercive citation. In its 2019 investigation of reviewers
suspected of coercing citations, Elsevier said that such studies would not need to be retracted, because their authors
were not responsible and the manipulation did not affect the research \citep{singhchawla2019elsevier}. The opposite
problem is circularity. A retraction for concerns about referencing gives the reference list as its reason, so a trace
built on reference lists that marks such a retraction may partly measure that reason. The graph
misses references that its sources do not deposit, and references registered in metadata but absent from the article
can add false links \citep{besancon2024sneaked}. Publication months are missing for part of the graph, and a month is
only a proxy for when a paper's references were chosen. Same-team pairs can be found only through recorded ORCID iDs,
which 6,858,990 of the 10,510,443 papers of Q carried for at least one author, so a partner with no shared recorded ORCID
author may still belong to the same team. The
variant restricted to papers with high ORCID coverage was not estimable, and in the hand-check 58 of 150 pairs shared an
author name.

The traces rest on fixed thresholds set from label-free sizing, not on significance against a null model of the
bipartite graph of citing papers and cited targets, which recent coordination detectors use
\citep{silva2026null,iannucci2026detectability}. A threshold flags every pair that is dense enough, including pairs that
chance alone would produce in a small literature, and the hand-check suggests that most flagged pairs are of this kind.
A null model could flag fewer and more specific pairs, and whether those mark later retraction is untested. Only some
alternative thresholds were tried. The work rule joins records by DOI and normalised title, so two language versions of
one article with different DOIs and titles count as partners, as do the 101 T1s pairs found by DOI marker, and a cited
article with two records can look rare and count twice. The hand-check and the coding of the Canadian journal's pairs
are post hoc and small, and an AI assistant coded them from metadata without a second coder, so their proportions are
rough. The study covers biomedical journal
articles from 2015 to 2023.

\subsection{Implications}\label{sec:disc-implications}
On current evidence, coordination traces should not be used as flags for individual papers. A coordinated citing
pattern describes a paper's references and nothing more, and benign sources of it are common. General coordination
detectors can also reinforce power imbalances \citep{magelinski2022sync}, and text-based flags already face questions of
language bias \citep{shao2026bias}. Screening services that consider reference-list signals should validate them against
later outcomes and against simple baselines, such as links to retracted papers and journal rates, before use. For
computational social science, the study illustrates a general point about moving detection methods between domains. A
trace that exposes coordination where positives are many and well labelled can lose its value where outcomes are rare,
delayed and clustered by investigation. Because the complete inference procedure was validated before the
traces were joined to post-cutoff labels, that loss of power was known in advance.
\section{Conclusions}\label{sec:conclusions}
This study translated signals that expose coordinated accounts on social media to the open citation graph and did not
establish an association with recorded later retraction. The primary association could not be estimated at this outcome
rarity. A broader pre-specified version of the signal had an odds ratio close to 1, with an interval below 2, and the
specified screening comparisons found no detectable gain at 10,000 papers from adding the coordination signals to an
established signal, citing already retracted papers. Bibliographic coupling has many benign sources, and a
post hoc check found one for 148 of 150 random flagged pairs. Later retractions cluster in a few journals and episodes. Lockstep groups, whose
later retractions were concentrated in four journals, merit further study on independent labels. Coordination signals
should be validated against later outcomes before they are used to flag papers.

\backmatter

\bmhead{Supplementary information}
Online Resource 1 (ESM\_1.pdf) holds the supplementary text, figures and tables. It gives the flow of papers, the
inference contract of the post-join procedure, the blind validation with its three rounds, the power of the complete
procedure and the target of the screening comparisons, the dependence diagnostics, duplicate works and title rules, the
robustness analyses, the retraction classes under E1s and E2 with the added value over S1, further screening metrics,
and the post hoc analyses, among them a hand-check of 150 random pairs, together with the run records behind each table
and figure.

\bmhead{Data, script, code and supplementary information availability}
The citation graph is the January 2024 OpenCitations release as parsed by \citet{arjomandi2024dataset}, and identifiers,
journals, dates and authors come from OpenCitations Meta \citep{ocmeta2024dump}. Retractions come from the Retraction
Watch database distributed by Crossref (repository commit of 30 October 2026), linked to the graph as in the earlier study
\citep{arjomandi2026prospective,arjomandi2026retracteddata}. The PubMed 2026 baseline is courtesy of the U.S. National
Library of Medicine. Journal names come from the ISSN Portal \citep{issn2026portal}. The code, the pre-specified design
with its hash history, both amendments and review history, the run records with checksums, and the group-level and
journal-level outputs that trace every number in this article to the run that produced it are archived at Zenodo
\citep{arjomandi2026coordarchive}, whose concept DOI \url{https://doi.org/10.5281/zenodo.24736842} resolves to the latest version. Per-paper traces, flags and ranks are not released. This is a reporting choice, not a restriction of the
source data, because a flag could be mistaken for an integrity label of a paper that was not retracted. All source data
and scripts needed to recompute the traces are identified above and in the repository. Online Resource 1 accompanies this preprint as a separate file.

\bmhead{Funding}
No funding was received for this research.

\bmhead{Conflict of interest disclosure}
The author of this article declares no financial conflict of interest with the content of this article. The author is
employed by Microsoft, which owns GitHub. The study used Microsoft Azure for computation and GitHub Copilot as described
in Sect.~\ref{sec:ai}, and it evaluates no product or service of Microsoft.

\bmhead{Ethics}
Not applicable. This non-interventional study analysed only public bibliographic metadata (OpenCitations, OpenCitations
Meta, PubMed and the Retraction Watch database distributed by Crossref). No one was contacted, and results are reported
only for groups of papers and for journals. Derived per-paper tables stay on the private analysis machine and are not
released. Retraction is not treated as proof of misconduct.

\bmhead{Author contributions}
Hossein Mohasel Arjomandi is the sole author and took all roles of the CRediT taxonomy, namely conceptualization, data
curation, formal analysis, investigation, methodology, project administration, resources, software, supervision,
validation, visualization, writing (original draft) and writing (review and editing).

\bmhead{Use of generative AI}
Documented in the Methods (Sect.~\ref{sec:ai}).

\bibliography{refs}

\end{document}